# Revisiting the Proposed Monoclinic Symmetry of $\alpha$-$Fe_2O_3$ (hematite): Assessment of Its Magnetic Structures and Implications for Altermagnetism

A. Martinelli[1], D. Peddis[2,3], S. Slimani[2,3]

[1] *CNR-SPIN, Corso F. M. Perrone 24, I-16152 Genova, Italy*

[2] *Department of Chemistry and Industrial Chemistry, University of Genoa, Via Dodecaneso 31, I-16146, Italy*

[3] *Istituto di Struttura Della Materia – CNR, Area Della Ricerca di Roma 1, Monterotondo Scalo (RM) I-00015, Italy*

## Abstract

Previous studies have claimed the existence of a monoclinic structural distortion in $\alpha$-$Fe_2O_3$ (hematite) at ambient conditions, based on microstructural analyses of high-resolution synchrotron X-ray powder diffraction data. In the present work, high-purity synthetic $\alpha$-$Fe_2O_3$ was analysed at room temperature using high-resolution synchrotron X-ray powder diffraction and pair distribution function analysis. Both methods consistently confirm that $\alpha$-$Fe_2O_3$ adopts a trigonal crystal structure, providing no experimental evidence for the previously proposed monoclinic distortion. Based on these findings and previously reported neutron diffraction results, the magnetic structures above and below the Morin transition are reassessed using symmetry analysis. The antiferromagnetic and weakly ferromagnetic structures are described by distinct magnetic irreducible representations and magnetic space groups. Furthermore, both magnetic structures belong to symmetry classes compatible with altermagnetism.

## 1. Introduction

$\alpha$-$Fe_2O_3$ (hematite) is a stable iron oxide under ambient conditions and a widely studied transition-metal oxide due to its abundance in nature and technological relevance [1]. Its trigonal corundum-type structure has been known for over a century [2] and has been confirmed by numerous subsequent investigations. However, the trigonal symmetry was questioned in previous works [3,4]. In ref. [3] the authors consider the established monoclinic magnetic space group $C2/c$ describing the antiferromagnetic ordering of $Fe^{3+}$ magnetic moments in hematite at room temperature and infer from it that the crystallographic structure of $\alpha$-$Fe_2O_3$ must also be monoclinic rather than trigonal. This conclusion is crystallographically unfounded, as it conflates the symmetry of the magnetic structure with that of the underlying crystal structure. The magnetic space group describes the symmetry of the magnetic moments ordering, whereas the crystallographic space group describes the symmetry of the atomic positions; these two symmetry descriptions are not required to coincide. Therefore, the assignment of the monoclinic magnetic space group $C2/c$ to the antiferromagnetic arrangement of hematite does not imply a monoclinic crystallographic structure, nor does it invalidate the trigonal $R\bar{3}c$ symmetry.

In a subsequent study [4], the same authors used high-resolution synchrotron X-ray powder diffraction data to further support their proposed monoclinic structural model for $\alpha$-$Fe_2O_3$. Diffraction data were fitted using both a trigonal model including anisotropic peak broadening and a monoclinic structural model. Anisotropic peak broadening was modelled using the phenomenological approach of Stephens [5], which foresees four independent anisotropic strain parameters in the hexagonal setting of the trigonal system; these parameters are denoted $S_{400}$, $S_{004}$, $S_{112}$, $S_{211}/3$ (hereinafter referred to as $S_{211}$ for brevity). In particular, for the trigonal symmetry the fourth strain parameter $S_{211}$ depends on the coefficient $[3h^3-3k^3+(k-h)^3]l$, that is a combination of Miller indices with $\bar{3}$ symmetry, thereby eliminating the pseudo-hexagonal symmetry. Fabrykiewicz *et al.* [4] found $S_{211} < 0$ and interpreted this result as evidence for a breaking of the trigonal symmetry.

A reliable determination of the crystallographic symmetry is essential for a consistent description of the magnetic structures and the symmetry-dependent properties. In the present work the crystal structure of $\alpha$-$Fe_2O_3$ has been re-examined by high-resolution synchrotron X-ray powder diffraction and pair distribution function analysis. The results confirm the trigonal symmetry, with no evidence for a monoclinic distortion. Based on these findings and our previous neutron diffraction analysis [6], the magnetic structures characterizing hematite above and below the Morin transition temperature (typically ranging in between 250 - 260 K in bulk hematite, depending on particle size, defects, impurities) are reported following the guidelines of the IUCR Commision on Magnetic Structures [7,8].

## 2. Experimental

The sample used for the present study belongs to a series of synthetic $\alpha$-$Fe_2O_3$ specimens prepared using different methods to investigate the dependence of structural and physical properties on the synthesis conditions [6]. Among these specimens, the best crystallized sample was obtained by a modified sol–gel auto-combustion method (see ref. [9] for details); the powder obtained after combustion was gently ground in a mortar and then annealed at 500 °C in ambient atmosphere to remove the residual organic constituents and to obtain the desired product. It was then subjected to a thermal-oxidative process in a muffle furnace at 1100 °C for 2 hours in air. After synthesis, the sample was characterised by several analytical techniques, including transmission electron microscopy, Mössbauer spectroscopy, DC magnetization measurements and neutron powder diffraction [6,10].

In this work, the structural properties of $\alpha$-$Fe_2O_3$ are revised in detail at different length scales by means of synchrotron X-ray elastic scattering. X-ray elastic scattering data were collected at room temperature at the ID22 beamline of the European Synchrotron Radiation Facility (ESRF- Grenoble, France) [11] using a wavelength $\lambda$ = 0.35465 Å; data were collected at 300 K. X-ray powder diffraction (XRPD) data were used for structural refinements carried out according to the Rietveld method [12] using the program FullProf [13]; in particular, a file describing the instrumental resolution function (obtained by using a $LaB_6$ standard sample) and a Thompson-Cox-Hastings pseudo-Voigt convoluted with axial divergence asymmetry function were used during calculations. In the final cycle, the following parameters were refined: the scale factor; the zero point of the detector; the background; the unit cell parameters; the atomic site coordinates not constrained by symmetry; the isotropic displacement parameters. Parameters defining line profiles provide information on the size of diffracting domains and on structural deformation (microstrain); at this scope, also the anisotropic strain parameters and the Lorentzian isotropic size parameter were included in the refinement.

To gain insights into the local structure, pair distribution function (PDF) analysis [14] was carried out. Reduction of the total scattering data was achieved using PDFgetX3 software [15]; data reduction was carried out with $Q_{max}$ = 26.5 Å. In this way, the following functions were obtained: the $I(\mathrm{Q})$ function (the background-corrected diffraction intensities), the total-scattering structure function $S(\mathrm{Q})$ (with intensities normalized by average scattering factors and corrected by a polynomial fit) and the $G(\mathrm{r})$ function (the reduced PDF) [16]. Full-profile fitting of the $G(\mathrm{r})$ function was carried out using the PDFgui software (version 2.0.4) [17]. In the last cycle of the fitting, the following parameters were refined: the scale factor; the unit-cell parameters; the atomic positions not constrained by symmetry; the anisotropic atomic displacement parameters, according to the space group symmetry. PDF data fitting was carried out by adopting different length scales, to unveil the evolution of the structural properties as a function of distance.

The analysis of the magnetic structures was carried out using neutron powder diffraction and communicated according to the guidelines of the International Union of Crystallography Commission on Magnetic Structures [7,8]. The reader is referred to Ref. [6] for a detailed analysis and discussion of the neutron diffraction data.

## 3. Results

### *3.1 X-ray powder diffraction analysis and Rietveld refinement*

Synchrotron XRPD data were used to test and compare the monoclinic $C2/c$ and the trigonal $R\bar{3}c$ structural models by Rietveld refinement. Both structural models yield a phase-pure $\alpha\text{-}Fe_2O_3$ sample, with no evidence of secondary phases.

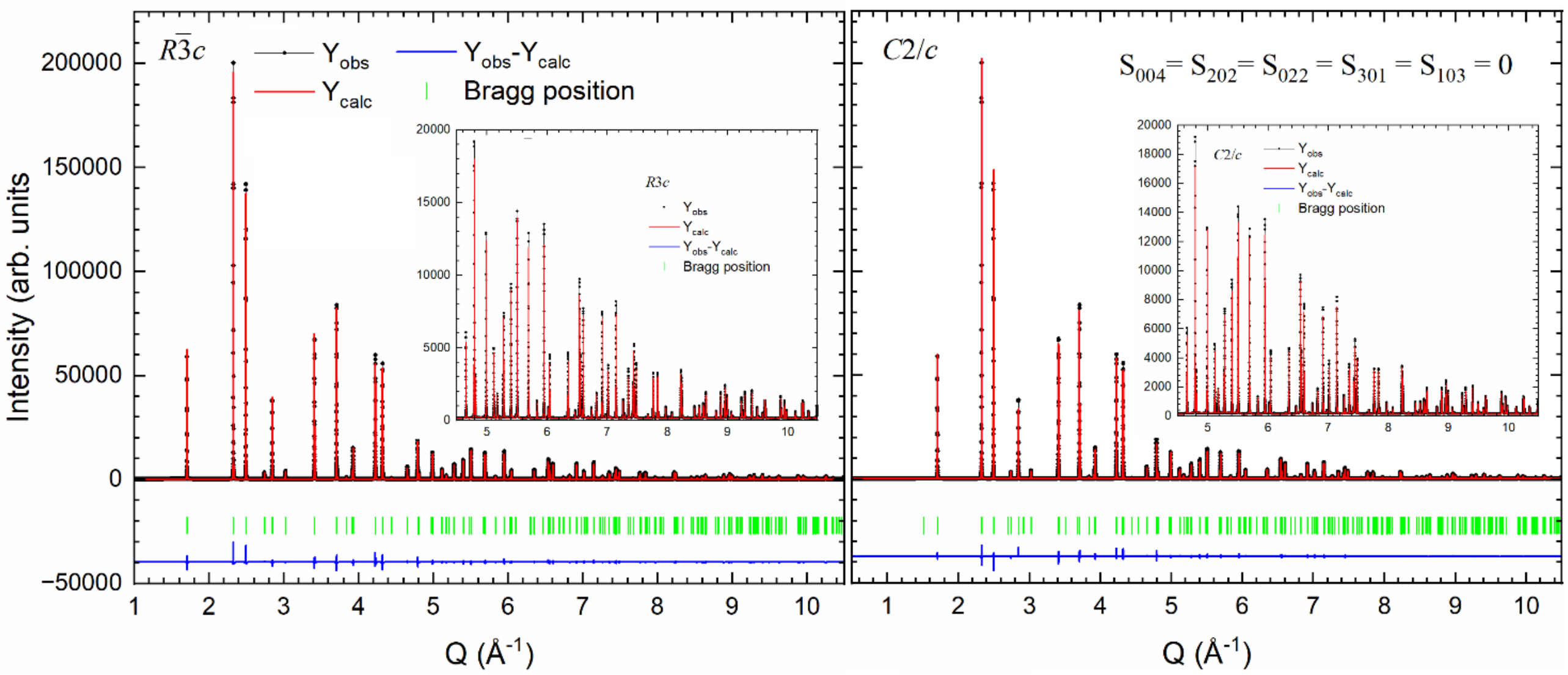

Figure 1 Rietveld refinement plots obtained using the trigonal (on the left) and the monoclinic (on the right; anisotropic strain parameters with components along [00*l*] fixed to zero) structural models; the insets show an enlarged view of the fit at higher Q-values.

The trigonal structural model provides an optimal fitting of the experimental data (Figure 1, on the left). Conversely, the refinement of the microstrain parameters of the monoclinic model poses significant problems. In fact, refinements carried out using microstrain parameters with a significant component along [00*l*] (that is the $S_{004}$, $S_{202}$, $S_{022}$, $S_{301}$, $S_{103}$ parameters in the Stephens’ notation [5]) converge to a false minimum, worsening the overall fit (Figure 2). By fixing these parameters to zero, an optimal fit is obtained also for the monoclinic structural model (Figure 1, on the right); structural parameters and refinement indicators are listed in Table 1. The structural parameters obtained using the monoclinic structural model are in very good agreement with those reported by Fabrykiewicz *et al.* [4].

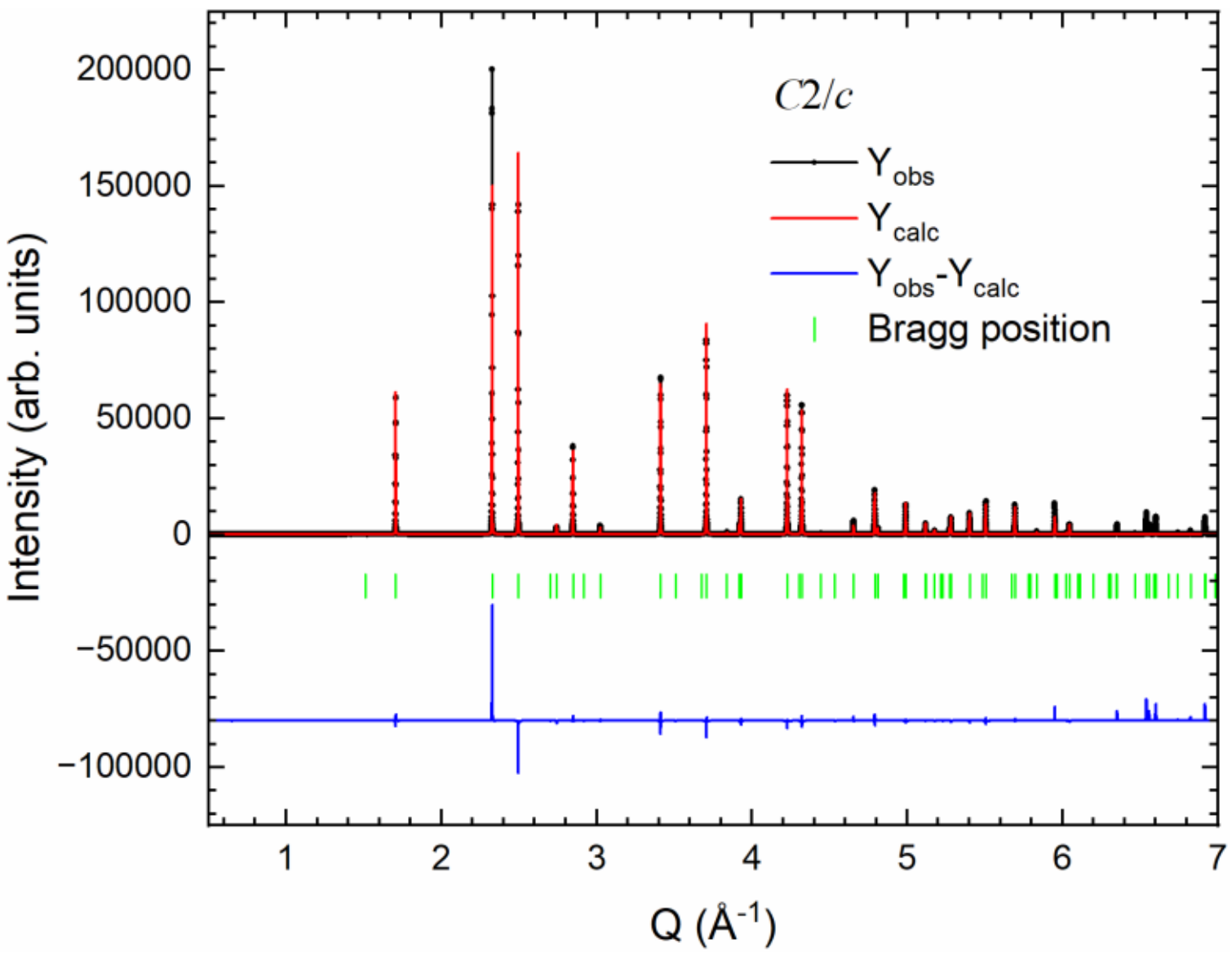

Figure 2 Rietveld refinement plot obtained using the monoclinic structural model including the anisotropic microstrain parameters with components along [00*l*] in the refinement.

Table 1 Structural data and refinement indicators obtained after Rietveld refinements; for the monoclinic structure, data refer to refinements performed with the anisotropic microstrain parameters $S_{004}$, $S_{202}$, $S_{022}$, $S_{301}$, $S_{103}$ fixed to zero.

| **Space group type** | | | | | | | | | |
|---|---|---|---|---|---|---|---|---|---|
| $R\bar{3}c$ (No. 167) | | | | | $C2/c$ (No. 15) | | | | |
| **Lattice parameters** (Å) | | | | | | | | | |
| $a$ | | $c$ | | | $a$ | $b$ | $c$ | $\beta$ | |
| 5.0358(1) | | 13.7490(1) | | | 9.6155(1) | 5.0363(1) | 13.7489(1) | 162.402(1) | |
| **Atomic positions** | | | | | | | | | |
| atom | Wyckoff site | $x$ | $y$ | $z$ | atom | Wyckoff site | $x$ | $y$ | $z$ |
| Fe | 12*c* | 0 | 0 | 0.1447(1) | Fe | 8*f* | 0.9994(1) | 0.9999(1) | 0.1443(1) |
| O | 18*e* | 0.3062(1) | 0 | ¼ | O(1) | 4*e* | 0 | 0.3077(1) | ¼ |
| | | | | | O(2) | 8*f* | 0.5395(1) | 0.8493(1) | 0.9433(1) |
| **Agreement factors** (%) | | | | | | | | | |
| Bragg *R*-factor | | *R*f-factor | | | Bragg *R*-factor | | *R*f-factor | | |
| 2.28 | | 1.34 | | | 2.19 | | 1.07 | | |

To further assess the validity of the monoclinic structural model, additional Rietveld refinements were performed using a conventional pseudo-Voigt peak-shape function, without accounting for anisotropic peak broadening. Remarkably, the trigonal model converges successfully and provides a satisfactory fit to the experimental data (Bragg *R*-factor = 1.74%; *R*f-factor = 1.04%), whereas, conversely, the monoclinic model fails to converge under the same conditions. This result further supports the trigonal structural model and provides no evidence that the observed anisotropic line broadening originates from a monoclinic distortion.

To investigate the symmetry relationship between the two structures, a symmetry-mode analysis was performed. The monoclinic $C2/c$ space group type is a maximal *translationengleiche* subgroup of the trigonal $R\bar{3}c$ space group type (transformation matrix: ⅓(−**a**+**b**−2**c**),−**a**−**b**,**c**; index = 3) and the desymmetrization is obtained by the condensation of the primary $\Gamma_3^+$ ($E_g$) soft mode. The symmetry-mode analysis of the displacive phase transitions was carried out using the program Amplimodes of the Bilbao Crystallographic Server [18,19]. After Rietveld refinement, the global amplitude of the symmetry-breaking $\Gamma_3^+$ mode is found to be very small, 0.0281(7) (Å), with the largest atomic displacements involving the O atoms (Figure 3). This suggests that the deviation from trigonal symmetry is minimal, if present.

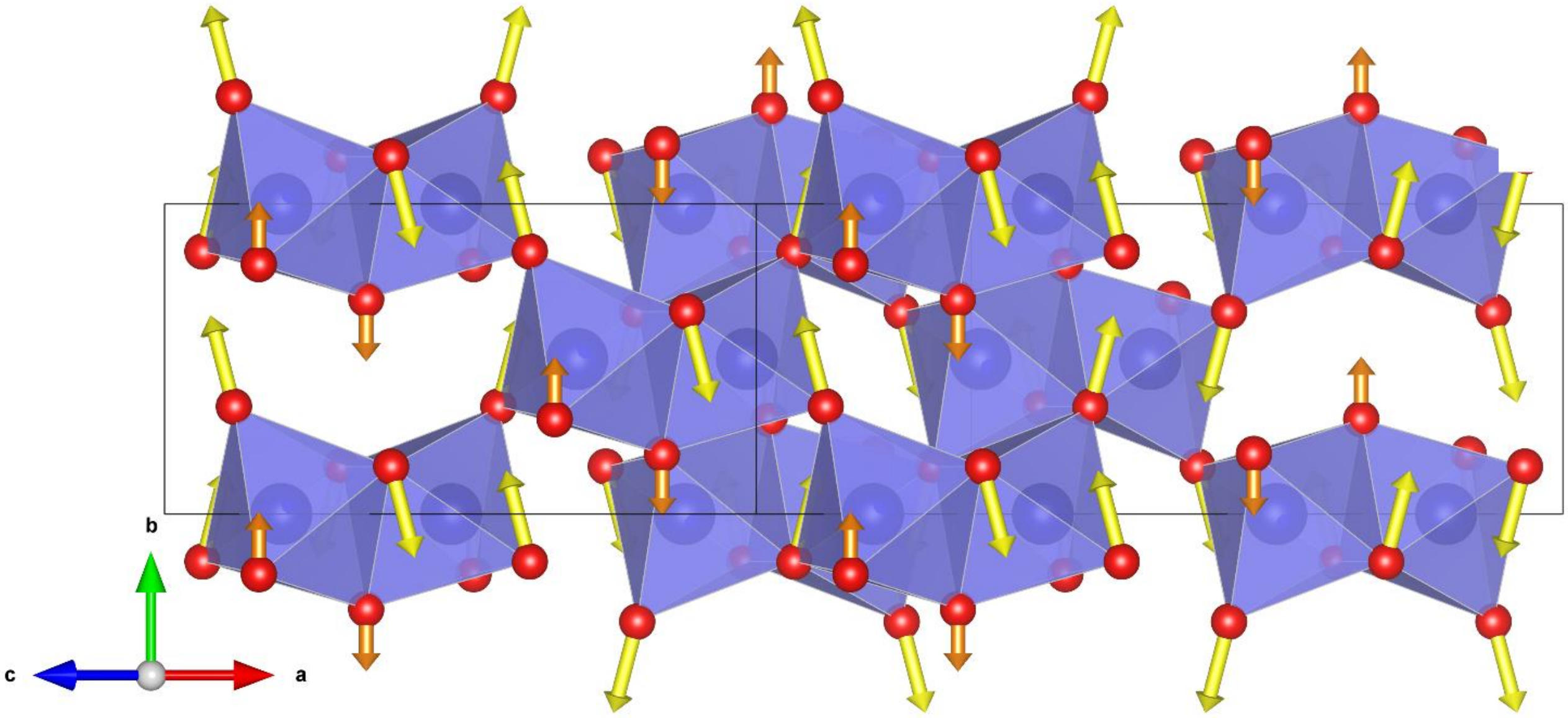

Figure 3 Expected atomic displacement patterns corresponding to the $\Gamma_3^+$ mode that would trigger the hypothetical $R\bar{3}c \rightarrow C2/c$ structural reduction; the O(2) atoms (Wyckoff site 8*f*) exhibit the largest displacement (yellow arrows).

In conclusion, although both structural models can reproduce the experimental XRPD pattern satisfactorily, the slight improvement achieved with the monoclinic model must be carefully assessed and critically examined to justify the proposed symmetry lowering (see § 4. Discussion). In particular, the constraints required to obtain a stable refinement and the failure of the monoclinic model to converge when anisotropic peak broadening is not considered raise concerns about the robustness of this structural model. Overall, these results further support the trigonal symmetry.

### *3.2 Pair distribution function*

The $G(\mathrm{r})$ function was fitted using trigonal and monoclinic structural models over different distance ranges to probe structural features at different length scales. The trigonal model includes 10 independent structural parameters (2 lattice parameters, 2 atomic positional parameters, 6 anisotropic displacement parameters), whereas the monoclinic model contains 27 independent parameters (4 lattice parameters, 7 atomic positional parameters, 16 anisotropic displacement parameters).

In the 20 – 50 Å range, where local distortion can be neglected, the two models yield comparable agreement factors ($R_w$ = 7.98% and 8.08% for the trigonal and monoclinic model, respectively). However, ten parameters describing atomic positions and anisotropic displacements in the monoclinic model exhibit strong correlations (correlation coefficient > 0.8), indicating that the model is over-parametrised (Table S1). Conversely, no significant correlations are observed by fitting the trigonal model, whose structural parameters are in excellent agreement with those obtained by Rietveld refinement (Table 2). The strong parameter correlations in the monoclinic model can be suppressed by refining only the lattice parameters; however, the agreement factor nearly doubles ($R_w$ = 14.61%) under these conditions. This result is consistent with the fact that the trigonal model provides the more appropriate description of the crystal structure in the intermediate distances (Figure 4).

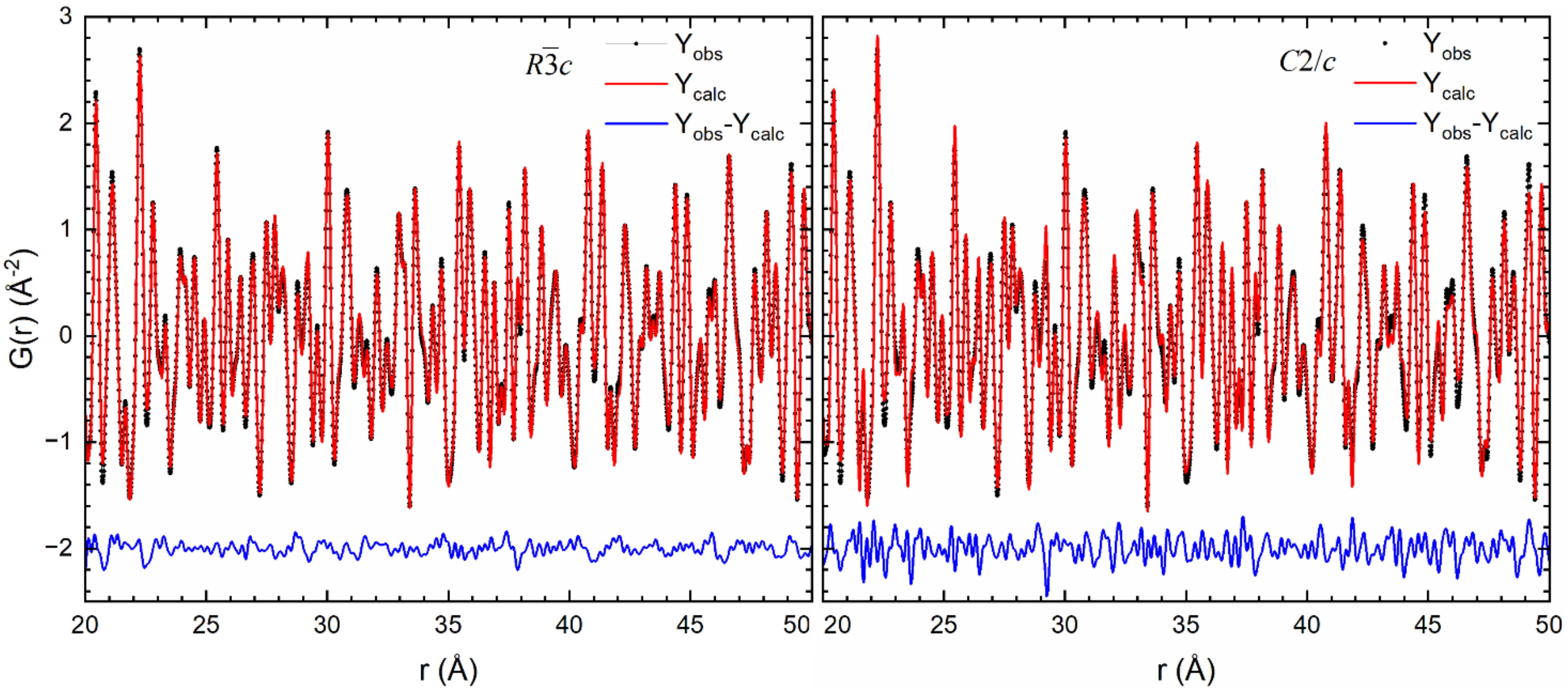

Figure 4 Experimental $G(r)$ function obtained for $\alpha$-$Fe_2O_3$ fitted with the $R\bar{3}c$ (on the left) and the $C2/c$ (on the right; only lattice parameters are refined) structural models in the $r$-region 20 - 50 Å.

Table 2 Structural data obtained by fitting the $G(r)$ function in the $r$-region 20 - 50 Å and using the trigonal $R\bar{3}c$ structural model.

| **Lattice parameters** (Å) | | | | |
|---|---|---|---|---|
| $a$ | | | $c$ | |
| 5.0359(5) | | | 13.748(3) | |
| **Atomic positions** | | | | |
| atom | Wyckoff site | $x$ | $y$ | $z$ |
| Fe | 12$c$ | 0 | 0 | 0.1447(3) |
| O | 18$e$ | 0.304(4) | 0 | ¼ |
| **Agreement factor** (%) | | $R_w$ | | 7.98 |

At the local scale, the number of strong correlations in the monoclinic model increases markedly, now involving the lattice parameters as well (Table S2), whereas no significant correlations are observed for the trigonal model. This finding indicates that the trigonal model provides a physically meaningful description of the structure even at the local scale (Figure 5; on the left).

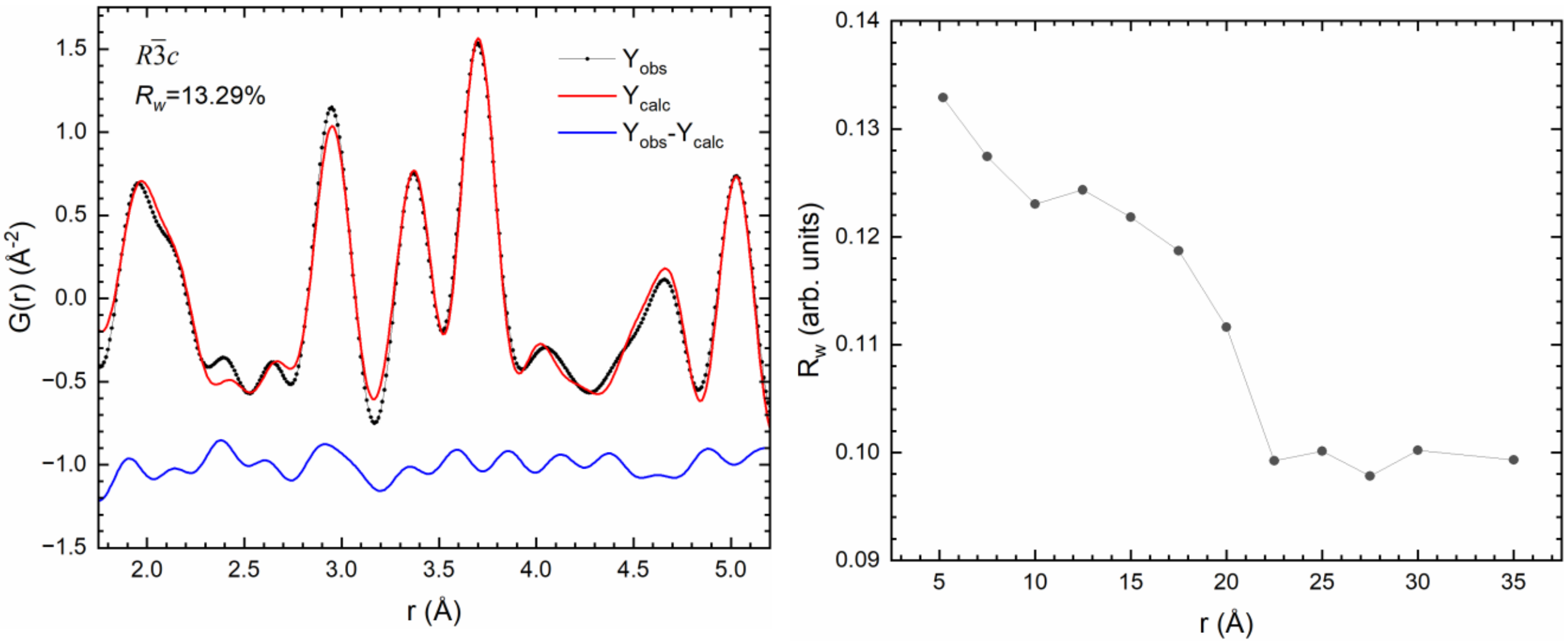

Figure 5 On the left: Experimental $G(r)$ function fitted with the $R\bar{3}c$ model in the $r$-region 1.75 – 5.20 Å. On the right; Evolution of the $R_w$ factor on distance.

By progressively fitting increasing distance ranges, it is possible to assess the extent of the local distortions in the crystal structure. Figure 5, on the right, shows a progressive decrease in the $R_w$ factor up to ~ 20 Å; beyond this distance, this parameter remains essentially constant, indicating that the effects of local distortions become negligible.

## 4. Discussion

The formation of a monoclinic structure can be typically identified in the XRPD pattern by *i*) peak splitting and/or *ii*) the appearance of reflections forbidden in the trigonal $R\bar{3}c$ space group type. None of these features can be observed in our synchrotron high-resolution XRPD data or in the difference curve obtained after Rietveld refinement using the trigonal structural model. Moreover, no significant intensity mismatches are detected that cannot be accounted for by the trigonal model. Fabrykiewicz *et al.* [4] report that the most intense monoclinic Bragg peak forbidden in the trigonal model is the $\bar{1}11$ reflection. However, its calculated intensity is extremely weak, with an estimated intensity ratio of ~ $4 \cdot 10^{-4}$ with respect to the trigonal 104 reflection. Therefore, even if this reflection were present in our experimental XRPD pattern, its contribution would be hardly distinguishable from the background scattering and could not be unambiguously identified.

To demonstrate the occurrence of symmetry reduction, it is thus imperative to successfully refine a monoclinic structure with a statistically meaningful improvement. Rietveld refinements reveal a faint improvement of the refinement indicators for the monoclinic structural model after fixing to zero the microstrain parameters with a significant component along [00*l*]. Given the larger number of structural and microstructural parameters refined for the monoclinic model, the statistical significance of the improvement obtained with the monoclinic model must be evaluated using the Hamilton *R*-factor ratio test [20]. For this purpose, the Bragg *R*-factor was considered, as it directly compares the integrated intensities of the observed and calculated Bragg reflections and is therefore more directly sensitive to differences in the structural model than profile agreement factors such as $R_{\mathrm{p}}$ or $R_{\mathrm{wp}}$. In the trigonal model there are 7 independent structural parameters (lattice parameters, atomic positions not fixed by symmetry, anisotropic microstrain parameters), whereas for the monoclinic model these parameters amount to 16. The number of the considered independent reflections are 177 (for the trigonal model). As a result, the dimension of the hypothesis is 9, whereas the degrees of freedom are 161. Thus, an interpolated pertinent value of $\mathscr{R}_{b,n-m,\alpha}$ at the 5% level of significance [20] is $\mathscr{R}_{9,161,0.05}$ ~ 1.074. The Bragg *R*-factor ratio results $\mathscr{R} = 1.041$, significantly lower than the critical value (*i.e.* ~ 1.074) expected for the addition of 9 parameters at the 95% confidence level. Therefore, the decrease in the Bragg *R*-factor obtained for the monoclinic refinement is not statistically significant, indicating that the diffraction data do not justify the lower symmetry model. In conclusion, the Hamilton *R*-factor ratio test indicates that the monoclinic model does not provide a statistically significant improvement over the trigonal model. Therefore, the trigonal hypothesis cannot be rejected, and the additional parameters introduced by the monoclinic model are not statistically justified by the data.

Table 3 Parameters with a correlation greater than 50% (after Rietveld refinement using the trigonal and the monoclinic structural model).

| Space group | Parameter 1 | Parameter 2 | Correlation (%) |
|---|---|---|---|
| $C2/c$ | $a$ | $c$ | 74 |
| | $a$ | $\beta$ | 74 |
| | $c$ | $\beta$ | 93 |
| | $x$ Fe | $z$ Fe | 100 |
| | $z$ O(2) | $y$ O(1) | 58 |
| | $z$ O(2) | $x$ O(2) | 87 |
| | $y$ O(1) | $x$ O(2) | 67 |
| | $\mathrm{S}_{220}$ | $\mathrm{S}_{121}$ | 96 |
| $R\bar{3}c$ | Scale factor | $B_{\mathrm{iso}}$ Fe | 75% |

Further insights against the monoclinic model can be drawn from the analysis of the correlations among the refined parameters (Table 3). First, it should be noted that the $a$ and $c$ lattice parameters are nearly identical for both structural models (Table 1). In fact, using the program Pseudo [21] of the Bilbao Crystallographic Server with the structural parameters refined for the monoclinic structural model as input, a $R\bar{3}c$ supergroup is obtained with lattice parameters $a$ = 5.0356 Å and $c$ = 13.7489

Å, which are exactly the same as the refined values for the trigonal structural model (Table 1). This result indicates that the monoclinic structure is basically a transformation of the trigonal structure. Therefore, the refinement cannot independently determine $a$, $c$ and $\beta$, as these parameters are geometrically linked. Remarkably, the correlation between the coordinates $x$ and $z$ of Fe is 100%; Fe is located at the 8*f* Wyckoff site (site symmetry: 1), meaning it has no symmetry constraints. The observed correlation indicates over-parametrization in the refinement, with $x$ and $z$ which are not independent. A similar argument applies to the correlation between the $x$ and $z$ coordinates of O(2). The high correlation between the anisotropic strain parameters $S_{220}$ and $S_{121}$ is also noteworthy. This is likely related to the fact that the strain parameters $S_{004}$, $S_{202}$, $S_{022}$, $S_{301}$, $S_{103}$ must be fixed to zero to avoid convergence to a false minimum. This indicates that anisotropic strain model used for the refinement of the monoclinic model is over-parameterized, that is the structural model contains significantly more free parameters than necessary, leading to unnecessary correlations and a less stable solution. Conversely, the only correlation exceeding 50% in the trigonal model involves the phase scale factor and the isotropic displacement parameter of Fe (75%; Table 3). Lattice parameters and atomic coordinates are not affected by this correlation, which therefore does not invalidate the assignment to trigonal symmetry.

Fabrykiewicz *et al.* [4] proposed a monoclinic symmetry for $\alpha$-$Fe_2O_3$ on the basis that the anisotropic strain parameter $S_{211}$ is negative when using the trigonal structural model. However, it is not clear how this conclusion is derived. In fact, the constraints on anisotropic strain parameters in the Stephens model for trigonal symmetry with hexagonal indices require $S_{301}/2 = -S_{031}/2 = S_{221}/3 = -S_{121}/3$ [5]. Therefore, a negative value of $S_{211}$ is physically meaningful. Indeed, our refinements also yield $S_{211} < 0$, fully consistent with the findings reported by Fabrykiewicz *et al.* [4]. For a trigonal structure $S_{211} \neq 0$ is allowed by symmetry, implying a trigonal metric rather than hexagonal, and cannot prove the suppression of the 3-fold axis. Regardless, the Stephens model accounts for a distribution of lattice metrics that affects the anisotropic broadening of the diffraction lines; it is not a direct measure of symmetry breaking.

Although not relevant to the case being examined here, it is important to note that the tensor describing microstrain broadening is a field tensor and, in contrast to property tensors, it is not necessarily constrained by the symmetry of the crystal structure [22]. Consequently, the symmetry of the strain field may be lower than that of the crystallographic structure when defects or microstructural features exhibit preferred orientations. In such cases, the anisotropic strain distribution can produce diffraction line broadening that is not compatible with the symmetry of the underlying structure. This situation has been reported, for example, for trigonal $Pb(Zr_{1-x}Ti_x)O_3$ samples, where pronounced anisotropic diffraction peak broadening could not be adequately described within the Stephens formalism assuming trigonal $R3m$ symmetry [23]. Instead, a satisfactory description of the diffraction profiles required lowering the symmetry down to monoclinic $Cm$. In that case, the apparent symmetry reduction arises from the nanoscale ferroelectric domain structure, which generates an anisotropic distribution of local strains and thus strongly affects the broadening of the diffraction lines [22,23]. This example illustrates that diffraction line broadening may mimic symmetry lowering even when the average structure retains a higher symmetry. However, this scenario does not apply to the present case of $\alpha$-$Fe_2O_3$. In our refinements the anisotropic diffraction line broadening is satisfactorily described within the Stephens restrictions for the trigonal $\bar{3}m$ structural model, without requiring any reduction of the crystallographic symmetry.

Having established that $\alpha$-$Fe_2O_3$ crystallizes in the trigonal system, it is now possible to define the symmetry of its magnetic structures. In fact, it is well established that, at approximately 948–953 K, hematite undergoes a transition to an antiferromagnetically ordered state characterized by a canting of the magnetic moments lying within adjacent $xy$ planes, giving rise to weak ferromagnetism (WFM). At around 263 K, the Morin transition takes place, leading to a new antiferromagnetic (AFM) structure in which the magnetic moments reorient along the $z$ axis. As reported in our previous work [6], neutron powder diffraction data show that both WFM and AFM structures are characterized by a $\mathbf{k} = (0,0,0)$ magnetic propagation wavevector. The little group $\mathbf{G_k} = R\bar{3}c$ associated with the propagation vector $\mathbf{k}$ (point $\Gamma$ in the Brillouin zone) contains 12 symmetry operations (Table 4). The irreducible representations (IRs) of $\mathbf{G_k}$ for the $12c$ Wyckoff position (occupied by the magnetic Fe atom in the trigonal structure) are one-dimensional or two-dimensional, and the magnetic representation decomposes into IRs as $\Gamma_{\mathrm{m}}(12c) = 1\ m\Gamma_1^+ \oplus 1\ m\Gamma_2^+ \oplus 2\ m\Gamma_3^+ \oplus 1\ m\Gamma_1^- \oplus 1\ m\Gamma_2^- \oplus 2\ m\Gamma_3^-$ (the prefix $m$ distinguishes the magnetic IRs from those that are even for time reversal; allowed Fourier coefficients are listed in Table 5). The magnetic subgroups corresponding to the different IRs are illustrated in Figure 6.

Table 4 Small irreducible representations of the little group $\mathbf{G_k}$ (symmetry operations are listed according to International Tables for Crystallography (2016). Volume A, Space-group symmetry in the hexagonal setting; $a = \sqrt{3}/2$) [6].

| **IRs** | **symmetry operations** | | | | | | | | | | | | | | | | | | | | | | | |
|---|---|---|---|---|---|---|---|---|---|---|---|---|---|---|---|---|---|---|---|---|---|---|---|---|
| | 1 | | $3^+$ 0,0,$z$ | | $3^-$ 0,0,$z$ | | 2 $x$,$x$,¼ | | 2 $x$,0,¼ | | 2 0,$y$,¼ | | 1 0,0,0 | | $-3^+$ 0,0,$z$; 0,0,0 | | $-3^-$ 0,0,$z$; 0,0,0 | | $c$ $x$,-$x$,$z$ | | $c$ $x$,2$x$,$z$ | | $c$ 2$x$,$x$,$z$ | |
| $m\Gamma_1^+$ | 1 | | 1 | | 1 | | 1 | | 1 | | 1 | | 1 | | 1 | | 1 | | 1 | | 1 | | 1 | |
| $m\Gamma_2^+$ | 1 | | 1 | | -1 | | 1 | | -1 | | -1 | | 1 | | 1 | | -1 | | 1 | | -1 | | -1 | |
| $m\Gamma_3^+$ | 1 | 0 | -½ | $-a$ | 1 | 0 | -½ | $a$ | -½ | $-a$ | -½ | $a$ | 1 | 0 | -½ | $-a$ | 1 | 0 | -½ | $a$ | -½ | $-a$ | -½ | $a$ |
| | 0 | 1 | $a$ | -½ | 0 | -1 | $-a$ | -½ | $-a$ | ½ | $a$ | ½ | 0 | 1 | $a$ | -½ | 0 | -1 | $-a$ | -½ | $-a$ | ½ | $a$ | ½ |
| $m\Gamma_1^-$ | 1 | | 1 | | 1 | | 1 | | 1 | | 1 | | -1 | | -1 | | -1 | | -1 | | -1 | | -1 | |
| $m\Gamma_2^-$ | 1 | | 1 | | -1 | | 1 | | -1 | | -1 | | -1 | | -1 | | 1 | | -1 | | 1 | | 1 | |
| $m\Gamma_3^-$ | 1 | 0 | -½ | $-a$ | -1 | 0 | -½ | $a$ | ½ | $a$ | ½ | $-a$ | -1 | 0 | ½ | $a$ | 1 | 0 | ½ | $-a$ | -½ | $-a$ | -½ | $a$ |
| | 0 | 1 | $a$ | -½ | 0 | 1 | $-a$ | -½ | $a$ | -½ | $-a$ | -½ | 0 | -1 | $-a$ | ½ | 0 | -1 | $a$ | ½ | $-a$ | ½ | $a$ | ½ |

Table 5 Fourier coefficients (of the allowed IRs) obtained from the basis vectors for the crystallographic orbit at the 12*c* site (atomic positions of Fe atoms); $u$, $a$, $b$, $c$ and $d$ represent the free parameters of the allowed magnetic structures [6].

| **Site** 12*c* | | | $m\Gamma_1^+$ | | | $m\Gamma_2^+$ | | | $m\Gamma_3^+$ | | | $m\Gamma_1^-$ | | | $m\Gamma_2^-$ | | | $m\Gamma_3^-$ | | |
|---|---|---|---|---|---|---|---|---|---|---|---|---|---|---|---|---|---|---|---|---|
| $x$ | $y$ | $z$ | $x$ | $y$ | $z$ | $x$ | $y$ | $z$ | $x$ | $y$ | $z$ | $x$ | $y$ | $z$ | $x$ | $y$ | $z$ | $x$ | $y$ | $z$ |
| 0 | 0 | $z$ | 0 | 0 | $u$ | 0 | 0 | $u$ | $a$ | $c$ | 0 | 0 | 0 | $u$ | 0 | 0 | $u$ | $a$ | $c$ | 0 |
| 0 | 0 | ½-$z$ | 0 | 0 | $-u$ | 0 | 0 | $u$ | $b$ | $d$ | 0 | 0 | 0 | $-u$ | 0 | 0 | $u$ | $-b$ | $-d$ | 0 |
| 0 | 0 | $-z$ | 0 | 0 | $u$ | 0 | 0 | $u$ | $a$ | $c$ | 0 | 0 | 0 | $-u$ | 0 | 0 | $-u$ | $-a$ | $-c$ | 0 |
| 0 | 0 | ½+$z$ | 0 | 0 | $-u$ | 0 | 0 | $u$ | $b$ | $d$ | 0 | 0 | 0 | $u$ | 0 | 0 | $-u$ | $b$ | $-d$ | 0 |

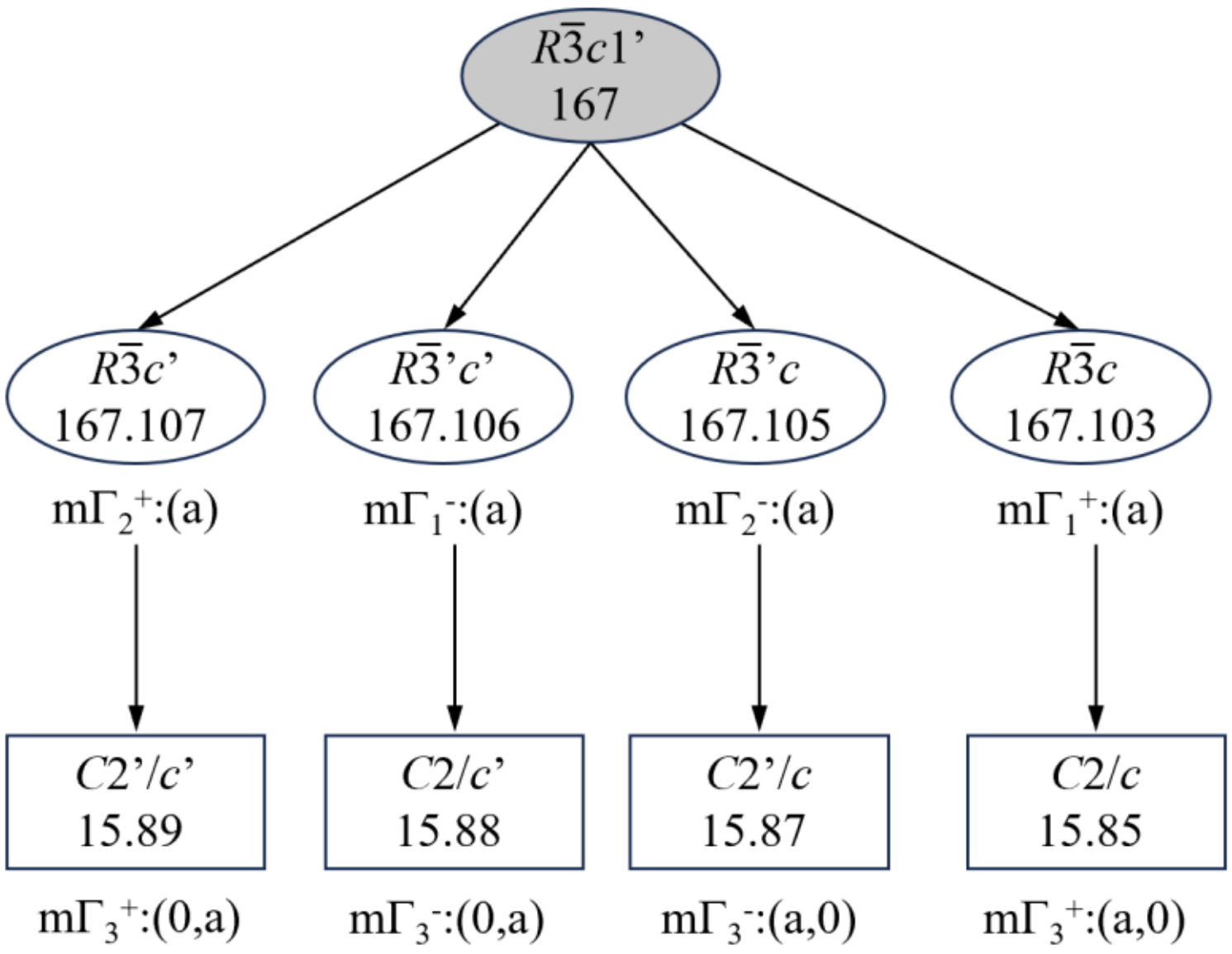

Figure 6 Subgroups of $R\bar{3}c.1$’ for a propagation vector **k** = [0,0,0] allowing a non-zero magnetic moment at Wyckoff position 12*c*; the corresponding IRs are indicated with their order parameter.

Remarkably, our neutron powder diffraction studies on hematite [6] have shown that the low-temperature magnetic state is characterized by the coexistence of a dominant AFM phase and a minor WFM phase. The residual magnetic intensity observed at the 003 reflection was demonstrated not to originate from a tilting of the AFM moments, as previously proposed [24,25,26,27], but rather from the persistence of the WFM phase at low temperature. The propagation vector **k** = (0,0,0) has a trivial single-arm star, while the magnetic representation contains several IRs. In particular, $m\Gamma_1^+$ and $m\Gamma_3^+$ describe distinct allowed magnetic structures corresponding to the AFM and WFM phases, respectively. Representation analysis shows that magnetic components along the *c* axis and within the *ab* plane belong to distinct IRs, implying that a homogeneous spin-rotation state would require the simultaneous condensation of distinct irreducible representations. Given the first-order character of the Morin transition, the system can instead undergo a discontinuous reorientation between these distinct magnetic states, resulting in the coexistence of the AFM ($m\Gamma_1^+$) and WFM ($m\Gamma_3^+$) phases below the Morin transition. Figure 7 shows the magnetic orderings that are observed above and below the Morin transition [6], whereas Table 6 and Table 7 provide the descriptions of the corresponding magnetic structures (magnetic space group types are indicated in both Belov-Neronova-Smirnova (BNS)/new unified (UNI) notation).

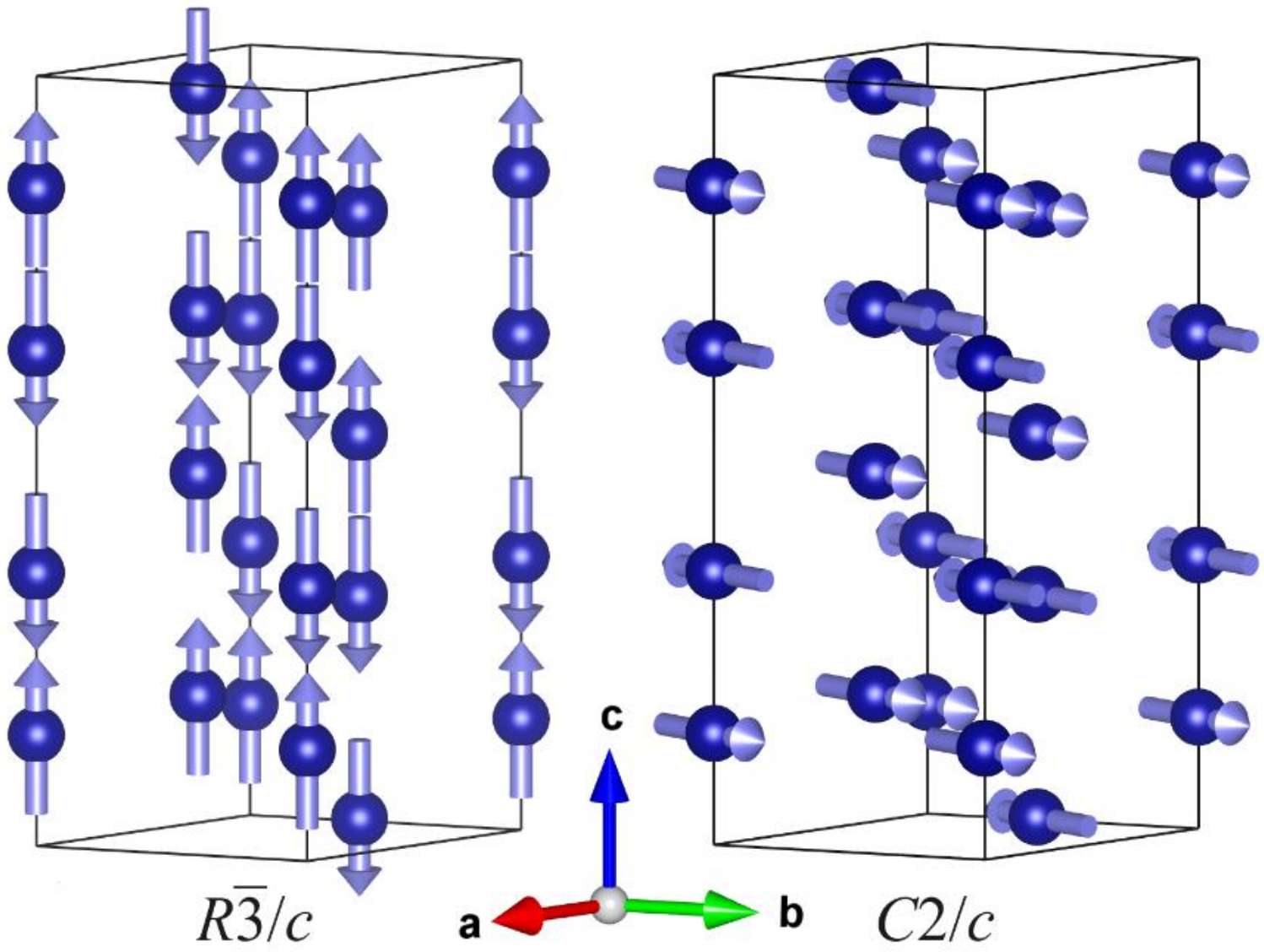

Figure 7 Representation of the different magnetic moment orderings characterizing the magnetic structures of $\alpha$-$Fe_2O_3$ at different temperatures: the $C2/c$ structure in the temperature range 950 - 263 K, the $R\bar{3}c$ structure below the Morin transition (263 K) [6].

Table 6 Description of the $R\bar{3}c$ magnetic structure of $\alpha$-$Fe_2O_3$ at 1.5 K (occurring in the temperature range 1.5 – 263 K).

| | | | | | |
|---|---|---|---|---|---|
| Parent space group (number) | $R\bar{3}c$ (167) | | | | |
| Transformation from parent basis to magnetic structure unit cell | (**a**, **b**, **c**; 0, 0 0) | | | | |
| Propagation vector | **k** = [0,0,0] | | | | |
| Magnetic space group type symbol (number) | $R\bar{3}c$ (167.103) (BNS) – $R\bar{3}c$ (167.1.1334) (UNI) | | | | |
| Transformation to standard setting of the magnetic space group | (**a**, **b**, **c**; 0, 0 0) | | | | |
| Magnetic point group (number) | $\bar{3}m$ (20.1.71) | | | | |
| Magnetic unit cell parameters (Å) | 5.0292(1), 5.0292(1), 13.7249(1), 90, 90, 120 | | | | |
| Magnetic space group symmetry operations (1st column) and centring operations (2nd column) | *x*, *y*, *z*, +1 | *x*, *y*, *z*, +1 | | | |
| | -*y*, *x*-*y*, *z*,+1 | *x*+⅓, *y*+⅔, *z*+⅔, +1 | | | |
| | -*x*+*y*, -*x*, *z*, +1 | *x*+⅔, *y*+⅓, *z*+⅓, +1 | | | |
| | *x*-*y*, -*y*, -*z*+½, +1 | | | | |
| | *y*, *x*, -*z*+½, +1 | | | | |
| | -*x*, -*x*+*y*, -*z*+½, +1 | | | | |
| | -*x*, -*y*, -*z*, +1 | | | | |
| | *y*, -*x*+*y*, -*z*, +1 | | | | |
| | *x*-*y*, *x*, -*z*, +1 | | | | |
| | -*x*+*y*, *y*, *z*+½, +1 | | | | |
| | -*y* -*x*, *z*+½, +1 | | | | |
| | *x*, *x*-*y*, *z*+½, +1 | | | | |
| Positions of magnetic atoms | Fe 0 | 0 | 0.1447(1) | | |
| Positions of non-magnetic atoms | O 0.3056(1) | 0 | ¼ | | |
| Magnetic atom, moment components ($m_x$, $m_y$, $m_z$), symmetry constraints and moment amplitude ($\lvert M\rvert$ in $\mu_B$) | Fe 0 | 0 | 4.20(2) | 0,0,$m_z$ | 4.20(2) |
| Primary IR and order parameter | $m\Gamma_1^+$:(a) (one-dimensional) | | | | |

Table 7 Description of the $C2/c$ magnetic structure of $\alpha$-$Fe_2O_3$ at 300 K (occurring in the temperature range 263 - 950 K).

| | | | | | |
|---|---|---|---|---|---|
| Parent space group (number) | $R\bar{3}c$ (167) | | | | |
| Transformation from parent basis to magnetic structure unit cell | (**a**, **b**, **c**; 0, 0 0) | | | | |
| Propagation vector | **k** = [0,0,0] | | | | |
| Magnetic space group type symbol (number) | $C2/c$ (15.85) (BNS) – $C2/c$ (15.1.92) (UNI) | | | | |
| Transformation to standard setting of the magnetic space group | (⅓**a**+⅔**b**+⅔**c**,-**a**,-⅓**a**-⅔**b**+⅓c;0,½,0) | | | | |
| Magnetic point group (number) | $2/m$ (5.1.12) | | | | |
| Magnetic unit cell parameters (Å) | 5.0358(1), 5.0358(1), 13.7490(1), 90, 90, 120 | | | | |
| Magnetic space group symmetry operations (1st column) and centring operations (2nd column) | *x*, *y*, *z*, +1<br>*x*-*y*+⅓, -*y*+⅔,-*z*+⅙,+1<br>-*x*, -*y*, -*z*, +1<br>-*x*+*y*+⅓, *y*+⅔, *z*+⅙, +1 | *x*, *y*, *z*, +1<br>*x*+⅓, *y*+⅔, *z*+⅔, +1<br>*x*+⅔, *y*+⅓, *z*+⅓, +1 | | | |
| Positions of magnetic atoms | Fe | 0 | 0 | 0.1447(1) | |
| Positions of non-magnetic atoms | O | 0.3062(1) | 0 | ¼ | |
| Magnetic atom, moment components ($m_x$, $m_y$, $m_z$), symmetry constraints and moment amplitude ($\lvert M\rvert$ in $\mu_B$) | Fe | 2.27(1) 4.54(2) | 0 | $m_x$,$m_y$,$m_z$ | 3.93(2) |
| Primary IR and order parameter | $m\Gamma_3^+$:(a,0) (two-dimensional) | | | | |

Notably, the magnetic space group type $C2/c$ allows three independent magnetic moment components ($m_x$, $m_y$, $m_z$); however, the *z*-component is absent in the present case (Table 7). This is because the magnetic structure is produced by $m\Gamma_3^+$, whose basis functions have components only within the *xy* plane. The $C2/c$ symmetry describes the final magnetic structure, whereas $m\Gamma_3^+$ denotes the magnetic irreducible representation responsible for generating that structure. Consequently, individual magnetic-moment components may be zero even when they are symmetry-allowed, without violating the overall $C2/c$ symmetry.

The spin-space symmetry of hematite was investigated using FINDSPINGROUP [28] for the experimentally determined magnetic structures. Both structures are classified as altermagnetic, with momentum-dependent spin splitting allowed both in the absence and in the presence of spin–orbit coupling (SOC). The symmetry-allowed spin textures differ between the two magnetic phases: they both exhibit a *g*-wave spin texture without SOC, whereas the $C2/c$ structure exhibits an *s*-wave texture and the low-temperature $R\bar{3}c$ structure a *d*-wave spin texture when SOC is included. These differences arise from the distinct magnetic symmetry constraints associated with the orientation of the magnetic moments in the two magnetic phases. The symmetry constraints on the anomalous Hall effect (AHE) also differ between the two structures. For the $C2/c$ structure, the AHE is forbidden without SOC, whereas SOC permits a nonzero *yz* component of the anomalous Hall conductivity, $\sigma_{yz}=-\sigma_{zy}$. In contrast, the AHE is symmetry-forbidden both with and without SOC for the low-temperature $R\bar{3}c$ structure. Furthermore, FINDSPINGROUP predicts that the quantum metric dipole, inverse mass dipole, and Berry curvature dipole vanish in both phases, irrespective of whether SOC is included. Overall, the symmetry analysis indicates that the reorientation of the antiferromagnetic order across the Morin transition changes the symmetry-allowed spin texture and AHE response while preserving the altermagnetic classification of both structures. These results are consistent with the established altermagnetic character of hematite and with the symmetry-dependent transport behaviour reported in previous theoretical and experimental studies [29,30].

## 5. Conclusions

In conclusion, high-resolution synchrotron XRPD data show no evidence of monoclinic peak splitting or forbidden reflections. Although the monoclinic refinement yields slightly lower Bragg *R*-factors (only when the microstrain parameters associated with a significant [00*l*] component are fixed to zero), the Hamilton *R*-factor ratio test indicates that this improvement is not statistically significant. Consequently, the diffraction data do not support a symmetry reduction. A negative $S_{211}$ microstrain parameter is physically allowed within the trigonal Stephens model; therefore, its negative value does not constitute evidence of monoclinic symmetry or suppression of the 3-fold axis. Additional Rietveld refinements further demonstrate the robustness of the trigonal structural model, which provides a satisfactory fit to the experimental data even when anisotropic diffraction line broadening is not accounted for, whereas the monoclinic model fails to converge under the same conditions. These results further indicate that the monoclinic structural model is inadequate to describe the experimental diffraction data and can therefore be ruled out.

The PDF analysis further supports the trigonal structural model at both intermediate and local length scales. In contrast, the monoclinic model exhibits strong parameter correlations and overparameterization, particularly at short distances. The analysis of the $R_w$ factor across distance ranges provides a quantitative measure of the spatial extent of local distortions, that are primarily confined to distances below approximately 20 Å. Overall, the combined XRPD and PDF analyses demonstrate that $\alpha$-$Fe_2O_3$ crystallizes at 300 K adopting a trigonal $R\bar{3}c$ symmetry and provide no experimental evidence for the previously proposed monoclinic distortion [3,4].

Establishing the crystallographic symmetry provides a consistent framework for describing the magnetic structures of hematite across the Morin transition. Based on previously reported neutron diffraction results and magnetic symmetry analysis, the antiferromagnetic and weakly ferromagnetic structures are associated with distinct irreducible representations and magnetic space groups. In particular, the magnetic structures developing in $\alpha$-$Fe_2O_3$ are found to pertain to $C2/c$ /$R\bar{3}c$ magnetic space groups above/below the Morin transition. Furthermore, spin-space symmetry analysis indicates that both magnetic structures retain an altermagnetic character, although the reorientation of the magnetic moments across the Morin transition modifies their symmetry-allowed spin textures and anomalous Hall responses. These findings highlight the importance of crystallographic and magnetic symmetry in understanding the relationship between magnetic ordering and electronic properties in hematite.

# SUPPLEMENTARY

Tables S1 and S2 shows the correlations greater that 80% obtained after PDF fitting using two different distance ranges and applying the monoclinic structural model. No parameter correlations exceeding 80% are conversely found in either distance ranges for the trigonal structural model.

Table S1 Parameters exhibiting correlation coefficients greater than 80% in the PDF fitting performed using the monoclinic structural model over the local distance range of 1.75-5.2 Å.

| Parameter 1 | Parameter 2 | Correlation (%) |
|---|---|---|
| scale | $c$ | 85.8 |
| scale | $u_{12}$ Fe | 87.9 |
| scale | $u_{23}$ Fe | -84.0 |
| scale | $u_{11}$ O(2) | 86.0 |
| scale | $u_{33}$ O(2) | 92.0 |
| scale | $u_{12}$ O(2) | 94.4 |
| scale | $u_{13}$ O(2) | -90.7 |
| scale | $u_{23}$ O(2) | -92.1 |
| $a$ | $\beta$ | 91.9 |
| $c$ | $u_{33}$ O(2) | 81.7 |
| $c$ | $u_{12}$ O(2) | 80.3 |
| $c$ | $u_{13}$ O(2) | -81.3 |
| $x$ Fe | $z$ Fe | 99.6 |
| $x$ Fe | $y$ O(1) | 87.8 |
| $z$ Fe | $y$ O(1) | 90.9 |
| $z$ Fe | $x$ O(2) | 81.7 |
| $y$ O(1) | $x$ O(2) | 84.0 |
| $y$ O(1) | $u_{11}$ O(1) | 80.3 |
| $y$ O(2) | $u_{11}$ O(2) | -81.8 |
| $y$ O(2) | $u_{33}$ O(2) | -83.7 |
| $y$ O(2) | $u_{13}$ O(2) | 83.8 |
| $u_{11}$ Fe | $u_{13}$ Fe | -92.7 |
| $u_{11}$ Fe | $u_{22}$ O(1) | 87.4 |
| $u_{33}$ Fe | $u_{13}$ Fe | -92.3 |
| $u_{12}$ Fe | $u_{23}$ Fe | -98.9 |
| $u_{12}$ Fe | $u_{11}$ O(2) | 85.3 |
| $u_{12}$ Fe | $u_{33}$ O(2) | 88.6 |
| $u_{12}$ Fe | $u_{12}$ O(2) | 93.8 |
| $u_{12}$ Fe | $u_{13}$ O(2) | -88.5 |
| $u_{12}$ Fe | $u_{23}$ O(2) | -94.0 |
| $u_{13}$ Fe | $u_{22}$ O(2) | -86.8 |
| $u_{23}$ Fe | $u_{11}$ O(2) | -83.0 |
| $u_{23}$ Fe | $u_{33}$ O(2) | -84.1 |
| $u_{22}$ Fe | $u_{12}$ O(2) | -91.4 |
| $u_{23}$ Fe | $u_{13}$ O(2) | 84.7 |
| $u_{23}$ Fe | $u_{23}$ O(2) | 92.6 |
| $u_{11}$ O(1) | $u_{33}$ O(1) | 88.1 |
| $u_{11}$ O(1) | $u_{13}$ O(1) | -95.6 |
| $u_{33}$ O(1) | $u_{13}$ O(1) | -94.7 |
| $u_{11}$ O(2) | $u_{33}$ O(2) | 96.6 |
| $u_{11}$ O(2) | $u_{12}$ O(2) | 86.0 |
| $u_{11}$ O(2) | $u_{13}$ O(2) | -98.6 |
| $u_{11}$ O(2) | $u_{23}$ O(2) | -86.7 |
| $u_{33}$ O(2) | $u_{12}$ O(2) | 91.1 |
| $u_{33}$ O(2) | $u_{13}$ O(2) | -99.6 |
| $u_{33}$ O(2) | $u_{23}$ O(2) | -90.1 |
| $u_{12}$ O(2) | $u_{13}$ O(2) | -90.4 |
| $u_{12}$ O(2) | $u_{23}$ O(2) | -99.3 |
| $u_{13}$ O(2) | $u_{23}$ O(2) | 90.0 |

Table S2 Parameters exhibiting correlation coefficients greater than 80% in the PDF fitting performed using the monoclinic structural model over the long-range distance interval of 20-50 Å.

| **Parameter 1** | **Parameter 2** | **Correlation (%)** |
|---|---|---|
| $x$ Fe | $z$ Fe | 99.7 |
| $u_{11}$ Fe | $u_{13}$ Fe | 95.7 |
| $u_{13}$ Fe | $u_{23}$ Fe | -94.5 |
| $u_{11}$ O(1) | $u_{33}$ O(1) | 89.4 |
| $u_{11}$ O(1) | $u_{13}$ O(1) | -97.8 |
| $u_{33}$ O(1) | $u_{13}$ O(1) | -96.6 |
| $u_{11}$ O(2) | $u_{33}$ O(2) | 83.5 |
| $u_{33}$ O(2) | $u_{13}$ O(2) | -95.9 |
| $u_{33}$ O(2) | $u_{13}$ O(2) | -95.6 |
| $u_{12}$ O(2) | $u_{23}$ O(2) | -98.8 |

# References

1 Morrish, A. H. (1994). *Canted Antiferromagnetism: Hematite*, World Scientific: London

2 Pauling, L. & Hendricks, S. B. (1925). J. Am. Chem. Soc. **47**, 781–790.

3 Przeniosło, R., Sosnowska, I., Stękiel, M., Wardecki, D., Fitch, A. & Jasiński, J. (2014). Physica B **449**, 72–76

4 Fabrykiewicz, P., Stękiel, M., Sosnowska, I. & Przeniosło, R. (2017). Acta Crystallogr B**73**, 27–32.

5 Stephens, P. W. (1999). J. Appl. Cryst. **32**, 281

6 Martinelli, A., Abdolrahimi, M., Omelyanchik, A., Maltoni, P., Laureti, S., Castagnotto, E., Barucca, G., Yaacoub, N., Locardi, F., Peddis, D. & Slimani, S. (2026). J. Phys. Chem. C **130**, 13904–13915.

7 Perez-Mato, J. M., Campbell, B. J., Garlea, V. O., Damay, F., Aurelio, G., Avdeev, M., Fernández-Díaz, M. T., Henriques, M. S., Khalyavin, D., Lee, S., Pomjakushin, V., Terada, N., Zaharko, O., Campo, J., Fabelo, O., Litvin, D. B., Petricek, V., Rayaprol, S., Rodriguez-Carvajal, J. & Von Dreele, R. (2024). Acta Cryst. B**80**, 219–234.

8 Damay, F. (2024). Acta Cryst. B**80**, 235–248.

9 Maltoni, P., Varvaro, G., Yaacoub, N., Barucca, G., Miranda-Murillo, J. P., Tirabzonlu, J., Laureti, S., Fiorani, D., Mathieu, R., Omelyanchik, A. & Peddis, D. (2025). J. Phys. Chem. C **129**, 591–599.

10 Slimani, S., Martinelli, A., Omelyanchik, A., Abdolrahimi, M., Castagnotto, E., Maltoni, P., Laureti, S., Barucca, G., Yaacoub, N., Locardi, F., Ramzan, A., Gaggero, L., Ferretti, M. & Peddis, D. (2026). Phys. Chem. Chem. Phys. **28**, 3963.

11 Fitch, A., Dejoie, C., Covacci, E., Confalonieri, G., Grendal, O., Claustre, L., Guillou, P., Kieffer, J., de Nolf, W., Petitdemange, S., Ruat, M. & Watier, Y. (2023). Synchrotron Rad. **30**, 1003–1012.

12 Young, R.A. (1993), *The Rietveld Method*, edited by R.A. Young, pp. 1-38, IUCr Monographs on Crystallography vol 5, Oxford University Press, Oxford,

13 Rodriguez-Carvajal, J. (1993) Physica B **55**, 192

14 Local Structure from Diffraction, Eds.: S. J. L. Billinge, M. F. Thorpe, Springer New York, 1998.

15 Juhás, P., Davis, T., Farrow, C. L. & Billinge, S. J. L. (2013). J. Appl. Cryst. **46**, 560

16 Egami, T., Billinge, S. J. L. (2003) *Underneath the Bragg Peaks: structural analysis of complex materials*, Pergamon materials series, Elsevier

17 Farrow, C. L., Juhas, P., Liu, J.W., Bryndin, D., Bozin, E.S., Bloch, J., Proffen, T., Billinge, S. J. L. (2007). J. Phys. Condens. Matter, **19**, 335219.

18 Orobengoa, D., Capillas, C., Aroyo, M. I. & Perez-Mato, J. M. (2009). J. Appl. Crystallogr. **42**, 820−833.

19 Perez-Mato, J. M., Orobengoa, D. & Aroyo, M. I. (2010). Acta Cryst. A**66**, 558−590.

20 Hamilton, W.C. (1965) Acta Cryst. **18**, 502

21 Capillas, C. & Tasci, E.S. (2011). G. de la Flor, D. Orobengoa. J.M. Perez-Mato and M.I. Aroyo. Z. Krist. **226**, 186–196.

22 Leineweber, A. (2011). Z. Kristallogr. **226**, 905–923.

23 Schönau, K. A., Schmitt, L. A., Knapp, M. & Fuess, H. (2007). R.-A. Eichel, H. Kungl, Mi. J. Hoffmann, Phys. Rev. B **75**, 184117.

24 Morrish, A. H., Johnston, G. B., Curry, N. A. (1963). Physics Letters **7**, 177

25 Nathans, R., Pickart, S. J., Alperin, H. A. & Brown, P. J. (1964). Rev. A **136**, 1641.

26 Krén, E., Molnàr, B., Svàb, E. & Zsoldos, E. (1974). St. Comm. **15**, 1707.

27 Hill, A. H., Jiao, F., Bruce, P. G., Harrison, A., Kockelmann, |W. & Ritter, C. (2008). Chem. Mater. **20**, 4891.

28 Yu, Y., Chen, X., Zhu, Y., Li, Y., Xiong, R., Li, J., Liu, Y., Liu, Q. (2026). National Science Review, nwag614

29 Šmejkal, L., González-Hernández, R., Jungwirth, T., Sinova, (2020) J.Sci. Adv. **6**, eaaz8809

30 Galindez-Ruales, E., Gonzalez-Hernandez, R., Schmitt, C., Das, S., Fuhrmann, F., Ross, A., Golias, E., Akashdeep, A., Lünenbürger, L., Baek, E., Yang, W., Šmejkal, L., Krishna, V., Jaeschke-Ubiergo, R., Sinova, J., Rothschild, A., You, C.Y., Jakob, G. & Kläui, M. (2025). Adv Mater. **37**, e05019.